\documentclass[letterpaper,11pt]{article}
\usepackage[T1]{fontenc}
\usepackage[utf8]{inputenc}
\usepackage[margin=1in]{geometry}
\usepackage{amsmath,amssymb,amsthm}
\usepackage[english]{babel}
\usepackage{algorithm}
\usepackage[noend]{algpseudocode}
\usepackage{todonotes}
\usepackage{xspace}
\usepackage{thmtools}
\usepackage{amsfonts}
\usepackage{graphicx}
\usepackage{sidecap}
\usepackage[noadjust]{cite}
\usepackage[hypertexnames=false]{hyperref}
\hypersetup{
    colorlinks=true,
    linkcolor=blue,
    citecolor=blue,
    urlcolor=cyan,
}
\usepackage{cleveref}
\usepackage{bbm}
\usepackage{comment}
\usepackage{xcolor}
\usepackage{framed}
\usepackage{pgf}
\usepackage{tikz}
\usepackage{wrapfig}
\usetikzlibrary{arrows,automata}
\usepackage{mathtools}
\usepackage{authblk}
\usepackage{array}

\declaretheorem[numberwithin=section]{theorem}
\declaretheorem[numberwithin=section]{lemma}

\declaretheorem[sharenumber=lemma]{corollary}

\declaretheorem[numberwithin=section]{definition}

\newcommand{\C}{{\mathcal C}}

\newcommand{\G}{{\mathcal G}}
\newcommand{\W}{{\mathcal W}}

\newcommand{\Oh}{\mathcal{O}}
\newcommand{\cupdot}{\mathbin{\mathaccent\cdot\cup}}

\renewcommand{\epsilon}{{\varepsilon}}

\DeclarePairedDelimiter\floor{\lfloor}{\rfloor}
\DeclarePairedDelimiter\abs{|}{|} 
\DeclarePairedDelimiter\pa{(}{)} 
\DeclarePairedDelimiter\spa{[}{]} 
\DeclarePairedDelimiter\hopa{[}{)} 
 
\DeclareMathOperator{\polylog}{polylog}

\algnewcommand{\LineComment}[1]{\State \(\triangleright\) #1}

\title{Deterministic Maximum $s$--$t$ Flow Using $\tilde{\mathcal{O}}(n^{3/2})$ Cut Queries\footnote{Partially supported by the Polish National Science Centre grant number 2023/51/B/ST6/01505.}}
\author[1]{Antoni Buraczewski}
\author[1]{Pawe\l{} Gawrychowski}
\affil[1]{Institute of Computer Science, University of Wrocław, Poland}
\date{}
\begin{document}

\maketitle
\thispagestyle{empty}

\begin{abstract}
We present a deterministic algorithm that recovers a maximum $s$--$t$ flow
in an undirected unweighted graph on $n$ vertices using $\Oh\pa{n\sqrt{n}\log n}$ cut queries.
The lower bound for recovering the flow is $\Omega\pa{\frac{n\sqrt{n}}{\log n}}$,
so our result is optimal up to polylogarithmic factors.
The same method is used to design a deterministic $\Oh\pa{n\sqrt{n}\log n}$-bit
communication protocol in the two-party communication model.
For both models, we further show that the algorithm achieves complexity
$\Oh\pa{n\sqrt{\nu\pa{G}}\log n+n\log^4 n}$, where $\nu\pa{G}$ is
the value of the maximum $s$--$t$ flow.

In the cut-query model, this improves upon the previous $\tilde\Oh\pa{n^{5/3}}$ bound
for deterministic algorithms [Anand, Saranurak, and Wang, SODA25] and the $n^{3/2 + o(1)}$
bound for randomized algorithms recovering the flow [Jiang and Terao, SODA27].
Additionally, this matches the $\tilde\Oh\pa{n^{3/2}}$ complexity of the current best randomized algorithm
for computing a minimum $s$--$t$ cut [Kenneth-Mordoch and Krauthgamer, STOC26].
In the two-party communication model, this improves upon the previous
$\tilde\Oh\pa{n^{11/7}}$ bound for deterministic algorithms
[Jiang, Nanongkai, and Sawettamalya, SODA26]
and the $\tilde\Oh(n^{3/2})$ bound for randomized algorithms [van den Brand, Song, and Weng, ICALP26].
\end{abstract}

\section{Introduction}

We consider the fundamental problem of computing, for a given undirected unweighted graph $G$
on $n$ vertices, a minimum cut between a pair of vertices $s$ and $t$. This is a partition of the
set of all vertices $V$ into $X$ and $V\setminus X$ such that $s\in X$, $t\in V\setminus X$,
and the number of edges with one endpoint in $X$ and the other in $V\setminus X$ is minimised.
By the max-flow min-cut theorem, the smallest number of edges in such a partition is equal
to the maximum flow from $s$ to $t$, denoted $\nu\pa{G}$.

We mainly work in the cut-query model, where the graph is unknown, and we can only access it via
cut queries.
A query $\operatorname{cut}\pa{X}$ returns the number of edges between $X$ and $V\setminus X$.
It is easy to see that with $\Oh\pa{1}$ such queries we can learn the number of edges
between any two disjoint vertex sets $X$ and $Y$.
The goal is to compute certain graph properties using only a few such queries.
We also consider the related two-party communication model, in which the
edges of the graph are split between two players who communicate by exchanging bits.
It is easy to see that the players can simulate any algorithm in the cut-query model
with a $\Oh\pa{\log n}$ overhead in the complexity.
Thus, any deterministic algorithm in the cut-query model gives
a deterministic protocol in the two-party communication model
(randomized algorithms give public-coin randomized protocols).

Rubinstein, Schramm, and~Weinberg~\cite{DBLP:conf/innovations/RubinsteinSW18}
were the first to consider the minimum $s$--$t$ problem in the cut-query model.
They gave an $\tilde\Oh\pa{n^{\frac 53}}$ randomized algorithm.
Then, Anand, Saranurak, and~Wang \cite{DBLP:conf/soda/Anand0001SW25}
show how to obtain a deterministic algorithm with the same complexity
by simulating Dinitz's algorithm. Additionally, their algorithm also recovers
a maximum $s$--$t$ flow.
Jiang, Nanongkai, and~Sawettamalya \cite{DBLP:conf/soda/JiangNS26} improved
the randomized complexity of computing a minimum $s$--$t$ cut to $\tilde\Oh\pa{n^{\frac 85}}$.
Recently, Kenneth-Mordoch and~Krauthgamer \cite{DBLP:conf/stoc/Kenneth-Mordoch26}
gave a randomized $\tilde\Oh\pa{n^{\frac 32}}$ cut-query algorithm for computing
a Gomory--Hu tree, thus solving the all-pairs minimum cut problem.
Very recently, Jiang and Terao~\cite{DBLP:conf/soda/JiangT27} obtained a randomized
algorithm that recovers a maximum $s$--$t$ flow using $n^{\frac 32+o(1)}$ queries.
More generally, their algorithm uses $n^{1+o(1)}\sqrt{\nu\pa{G}}$ queries.
For recovering a maximum $s$--$t$ flow, the output might consist of $\Theta\pa{n\sqrt{n}}$,
so $\Omega\pa{\frac{n\sqrt{n}}{\log n}}$ queries are necessary, see~\cite[Lemma 1.8]{DBLP:conf/stoc/Kenneth-Mordoch26}.
As mentioned earlier, any algorithm in the cut-query model implies a protocol
in the two-party communication model. Further, there are randomized $\tilde\Oh\pa{n^{\frac32}}$-bit protocols using continuous optimization
techniques~\cite{vandenbrand_et_al:LIPIcs.ICALP.2026.46,DBLP:journals/corr/Gholizadehabs-2510-03427},
and a deterministic $\tilde \Oh\pa{n\nu\pa{G}^{\frac 47}}$ protocol~\cite{DBLP:conf/soda/JiangNS26},
which implies $\tilde \Oh\pa{n^{\frac {11}7}}$.

\begin{table}
\small
\centering
\begin{tabular}{| >{\raggedright\arraybackslash}m{6.8cm} |
        >{\raggedright\arraybackslash}m{4.1cm} | >{\raggedright\arraybackslash}m{4.2cm} |}
    \hline
    \textbf{Paper} & \textbf{Complexity} & \textbf{Notes} \\
    \hline
    Rubinstein, Schramm, and~Weinberg \cite{DBLP:conf/innovations/RubinsteinSW18} & $\tilde\Oh\pa{n^{5/3}}$ & randomized\\
    Anand, Saranurak, and~Wang \cite{DBLP:conf/soda/Anand0001SW25} & $\tilde\Oh\pa{n^{5/3}}$ & deterministic, recovers flow \\
    Jiang, Nanongkai, and~Sawettamalya \cite{DBLP:conf/soda/JiangNS26} & $\tilde\Oh\pa{n^{8/5}}$ & randomized  \\
    Kenneth-Mordoch and~Krauthgamer \cite{DBLP:conf/stoc/Kenneth-Mordoch26} & $\tilde \Oh\pa{n^{3/2}}$ & randomized\\
    Jiang and Terao \cite{DBLP:conf/soda/JiangT27} & $n^{3/2+o(1)}$ & randomized, recovers flow \\
    Jiang and Terao \cite{DBLP:conf/soda/JiangT27} & $n^{1+o(1)}\sqrt{\nu\pa{G}}$ & randomized, recovers flow \\
    \textbf{This paper} & $\Oh\pa{n^{3/2}\log n}$ & deterministic, recovers flow \\
    \textbf{This paper} & $\Oh\pa{n\sqrt{\nu\pa G}\log n+n\log^4 n}$ & deterministic, recovers flow \\
    \hline
\end{tabular}

\caption{Algorithms for $s$--$t$ cuts in the cut-query model.}
\end{table}

We present a deterministic $\tilde \Oh\pa{n^{\frac 32}}$ algorithm
for computing a minimum $s$--$t$ cut, improving upon the previous best deterministic
$\tilde \Oh\pa{n^{\frac 53}}$ algorithm~\cite{DBLP:conf/soda/Anand0001SW25}
and matching the complexity of
the current best randomized algorithm~\cite{DBLP:conf/stoc/Kenneth-Mordoch26}.
Additionally, we recover a maximum flow in the same complexity, thus matching
the lower bound up to polylogarithmic factors.

\begin{restatable}{theorem}{main}
    \label{th:main}
    We can learn the flow subgraph of an undirected unweighted graph $G$ by
    a deterministic algorithm using $\Oh\pa{n\sqrt n\log n}$ cut queries
    in the cut-query model or using $\Oh\pa{n\sqrt n\log n}$ bits of communication
    in the two-party communication model.
\end{restatable}

More generally, we establish the following:

\begin{restatable}{theorem}{mainbetter}
    \label{th:main_better}
    Let $G$ be an undirected unweighted graph.
    We can learn the flow subgraph of $G$ by
    a deterministic algorithm using $\Oh\pa{n\sqrt{\nu\pa G}\log n+n\log^4 n}$ cut queries
    in the cut-query model or using $\Oh\pa{n\sqrt{\nu\pa G}\log n+n\log^4 n}$ bits of communication
    in the two-party communication model.
\end{restatable}

As an application, we consider computing a global minimum cut.
In the cut-query model, this can be done in $\tilde \Oh\pa{n}$ queries by
a randomized algorithm~\cite{DBLP:conf/innovations/RubinsteinSW18}.
Regarding deterministic approaches, Anand, Saranurak,
and Wang~\cite{DBLP:conf/soda/Anand0001SW25} gave an algorithm with complexity
$\tilde \Oh\pa{n^{\frac 53}}$ by providing a reduction to maximum $s$--$t$ flow
for graphs with bounded weights.
This was recently improved by Kenneth-Mordoch to $\tilde\Oh\pa{n^{\frac 32}}$
in~\cite{DBLP:conf/sosa/Kenneth-Mordoch27}.
We show that our approach can also be generalized to graphs with bounded weights
(see~\Cref{th:weighted}).
Thus, by the reduction from~\cite{DBLP:conf/soda/Anand0001SW25}, we
recover Kenneth-Mordoch's complexity:

\begin{restatable}{theorem}{globalcut}
    \label{th:global_cut}
    We can compute a global minimum cut in an undirected unweighted graph $G$ by
    a deterministic algorithm using $\tilde\Oh\pa{n^{3/2}}$ cut queries.
\end{restatable}

\paragraph{AI disclosure. } The authors used AI tools for literature search,
detecting calculation errors and gaps in reasoning, and proofreading.
All ideas and proofs were designed without such tools.

\section{Technical overview}
\label{sec:overview}

\subsection{Previous work}

We build upon the work of Jiang, Nanongkai, and Sawettamalya~\cite{DBLP:conf/soda/JiangNS26}.
We now sketch their approach, with some minor changes, highlighted explicitly in the text.
The algorithm has two phases: the first phase explicitly finds
a subgraph $H \subseteq G$ with an $s$--$t$ flow of value at least $\nu\pa{G}-\Delta$,
where $\Delta$ is a parameter.
Then, the second phase is an adaptation of the approach
by Rubinstein, Schramm, and Weinberg~\cite{DBLP:conf/innovations/RubinsteinSW18}
(which is randomized). The complexity of the first phase is
$\tilde\Oh\pa{\frac{n^2}{\sqrt{\Delta}} + \frac{n^3}{\Delta^2}}$
and of the second phase is $\tilde\Oh\pa{n^{4/3}\Delta^{1/3}}$.
Balancing the terms with $\Delta=n^{4/5}$ gives complexity $\tilde\Oh\pa{n^{8/5}}$.

In our description, we only outline the first phase
(since our algorithm improves the first phase and does not use the second phase).
The aim is to explicitly find a subgraph $H$ with almost the same flow value as $G$.
Ideally, we would like to proceed in several steps as follows.
In each step we are explicitly given a subgraph $H \subseteq G$
with an $s$--$t$ flow of value at least $\nu\pa{G}-k$, and we expand it to an
(also explicit) subgraph with flow at least $\nu\pa{G}-k'$, where $k'=\frac{k}2$.\footnote{
If $k>1$ is odd, we can take $k' = \frac{k-1}2$.
It only matters that $k'=\Theta(k)$ and $k-k'=\Theta(k)$.}
Iterating this procedure for $k=n,\frac n2, \frac n4, \dots, \Delta$
would give us the required flow subgraph with $\nu\pa{H} \geq \nu\pa{G}-\Delta$.

As in fact we don't yet know $\nu\pa{G}$, we need to proceed slightly differently.
First, let $f$ be a parameter chosen such that
$f \in \spa{\nu\pa{G}-\Delta, \nu\pa{G}}$.
The value of $f$ is obtained with a (randomized) algorithm finding
a $\pa{1+\frac{\Delta}{n}}$-approximation of the minimum cut value
using $\tilde\Oh\pa{\frac{n^3}{\Delta^2}}$ queries.
Let $k'<k \leq f$ be parameters
and assume that $\nu\pa{H} \geq f-k$.
The procedure uses some queries and expands $H$ to an explicitly known graph
$H\subseteq H_{\textnormal{after}}\subseteq G$ such that
$\nu\pa{H_{\textnormal{after}}} \geq f-k'$.
This procedure is used for
$(k,k') = \pa{f, \frac f2},\pa{\frac f2, \frac f4}, \dots, \pa{2\Delta, \Delta}$
and the resulting subgraph $H$ satisfies
$\nu\pa{G}-\nu\pa{H} = (\nu\pa{G}-f)+(f-\nu\pa{H}) \leq \Oh\pa{\Delta}$,
which is exactly the goal of the first phase.

Expanding $H$ is based on decreasing the total weight of witnesses
defined as follows.
We note that the original definition was slightly different, and we discuss this formally in~\Cref{sec:weighted}.

\begin{definition}[Witness]
    Let $k' < f$ be fixed parameters.
    For an $s$--$t$ cut $(S, T)$ in a graph $\G$ define its weight:
    \[
        \W_{\G}(S, T) = \max\pa{2^{f-k'- \abs{E_{\G}(S, T)}}-1, 0}.
    \]
    An $s$--$t$ cut $(S, T)$ is called a \emph{witness} of a graph $\G$
    if $\W_{\G}(S, T) > 0$.
    Moreover, let $\W_{\G}$ be the total weight of all $s$--$t$ cuts.
\end{definition}

It follows directly from the definition that $\W_{\G} > 0$ (the set of witnesses is nonempty)
if and only if $\nu\pa \G < f-k'$.
Indeed, each $s$--$t$ cut of value at most $f-k'-1$ has weight at least $2^1-1 = 1$,
and is thus a witness.
Moreover, if $(S, T)$ is a witness, then $\W_{\G}(S, T) = 2^{f-k'- \abs{E_{\G}(S, T)}}-1$.

The current $H$ is known explicitly.
Thus, we can recompute (in exponential time but without queries) $\W_H$
after adding any new edge.
Adding an edge to $H$ does not increase $\W_H$.
Moreover, the weights of witnesses are chosen such that there exists an edge that,
after being added to $H$, decreases $\W_H$ multiplicatively.
The algorithm iteratively finds such an edge:
it decreases $\W_H$ by an $\Omega\pa{\frac{\sqrt k}n}$ fraction.
The following result is essentially the same as in~\cite{DBLP:conf/soda/JiangNS26},
but for different weights (we prove it in~\Cref{sec:weighted}):

\begin{lemma}[similar to {\cite[Section 5]{DBLP:conf/soda/JiangNS26}}]
    \label{lem:removing_witnesses_basic}
    Assume $f \leq \nu\pa G$ and $\nu\pa{H} \geq f-k$.
    Then there exists an edge $e \in G \setminus H$ such that
    \[
        \W_{H \cup \{e\}} \leq \pa{1-\Omega\pa{\frac{\sqrt k}{n}}}\cdot \W_H.
    \]
    Moreover, $e$ can be found deterministically using $\Oh\pa{\log n}$ queries
    in the cut-query model or using $\Oh\pa{\log n}$ bits of communication
    in the two-party communication model.
\end{lemma}

The initial total weight of witnesses can be bounded trivially by $2^{\Oh\pa{n}}$,
since there are at most $2^n$ cuts and, as $\nu\pa H \geq f-k$,
each has weight less than $2^{k-k'}$.
After some number of iterations, the algorithm reaches $\W_H = 0$, i.e., it obtains a subgraph
$H_{\textnormal{after}}$ with $\nu\pa{H_{\textnormal{after}}} \geq f-k'$.
The number of iterations is at most
\[
-\log_{1-\Omega\pa*{\frac{\sqrt{k}}{n}}}{2^{\Oh\pa{n}}} = \Oh\pa*{\frac{n^2}{\sqrt{k}}}.
\]
The number of queries used by the procedure expanding $H$ is thus
$\Oh\pa*{\frac{n^2\log n}{\sqrt{k}}}$.
Recall that the procedure is used for $k=f, \frac f2, \frac f4, \dots, 2\Delta$,
which gives $\Oh\pa*{\frac{n^2\log n}{\sqrt{\Delta}}}$ queries in total for expanding $H$.

\subsection{Our work}

We describe the ideas behind computing a maximum $s$--$t$ flow 
with $\tilde\Oh\pa{n\sqrt n}$ queries in the cut-query model. Our starting point
is the approach of Jiang, Nanongkai, and Sawettamalya~\cite{DBLP:conf/soda/JiangNS26}.

Our main contribution is improving the procedure expanding $H$.
We show how to define witnesses differently so that their initial total weight is much smaller.
This way the procedure uses fewer queries,
which enables us to find a subgraph $H$ such that $\nu\pa H = \nu\pa G - \Oh\pa{1}$.
Previously, the required number of queries was only sufficient to achieve
a weaker guarantee $\nu\pa H = \nu\pa G - \Oh\pa{\Delta}$ for $\Delta = n^{4/5}$.
Because of this improvement, we then use a simple deterministic search for augmenting paths 
(a simulation of the Ford--Fulkerson algorithm)
instead of using a randomized algorithm~\cite{DBLP:conf/innovations/RubinsteinSW18}.
Jiang, Nanongkai, and Sawettamalya~\cite{DBLP:conf/soda/JiangNS26} could not use Ford--Fulkerson,
because this would result in an $\tilde\Oh\pa{n\Delta} = \tilde\Oh\pa{n^{9/5}}$ algorithm.

The second use of randomization in~\cite{DBLP:conf/soda/JiangNS26} is finding
the value of $f$ such that $f \leq \nu\pa{G}$ and $\nu\pa{G}-f$ is small
(which was resolved using an approximation of the minimum cut).
However, we observe that since the whole procedure expanding $H$ is deterministic,
if we use a value $f > \nu\pa{G}$, the assumptions of the procedure are not satisfied
and we can simply terminate the procedure if it uses more queries than it should.
Thus, we use binary search to find the value of $f$.
If for a given value of $f$ we find $H$ with $\nu\pa{H} \geq f-\Oh\pa{1}$ using
a small number of queries, then we try a larger $f$ and otherwise we try a smaller $f$.
Since for every value $f\leq \nu\pa G$ we succeed, the largest value of $f$ used in binary search
for which we succeed is always at least $\nu\pa{G}$.
Thus, this binary search finds a subgraph $H$ for which $\nu\pa{H} \geq \nu\pa{G}-\Oh\pa{1}$.
In the main algorithm, we perform binary search in a slightly different way than in this outline
to save a $\log n$ factor.

To define witnesses, we will find a small set of $s$--$t$ cuts $\C$ such that if all cuts from $\C$ have value
in $H$ at least $f-k'$, then all $s$--$t$ cuts have value in $H$ at least $f-k'$.
Then, we only consider these cuts as witnesses and proceed as earlier.
Our algorithm uses a generalization of~\Cref{lem:removing_witnesses_basic}.
For a set of cuts $\C$, let $\W_\G(\C)$ denote the total weight of cuts in $\C$.
We can efficiently decrease the value of $\W_H(\C)$:

\begin{lemma}[Generalized~\Cref{lem:removing_witnesses_basic}]
    \label{lem:removing_witnesses}
    Assume $k'=\frac{k}2$, $f \leq \nu\pa G$ and $\nu\pa{H} \geq f-k$.
    Let $\C$ be any set of $s$--$t$ cuts.
    Then there exists an edge $e \in G \setminus H$ such that
    \[
        \W_{H \cup \{e\}}\pa{\C}
        \leq \pa{1-\Omega\pa{\frac{\sqrt k}{n}}}\cdot \W_{H}\pa{\C}.
    \]
    Moreover, $e$ can be found deterministically using $\Oh\pa{\log n}$ queries
    in the cut-query model or using $\Oh\pa{\log n}$ bits of communication
    in the two-party communication model.
\end{lemma}

The aim now is to find an appropriate set $\C$.
A trivial choice is to let $\C$ be the set of all cuts. 
This bounds the total weight of initial witnesses by $2^{\Oh\pa{n}}$:
there are $2^n$ cuts and each cut $(S, T)$ has weight at most
$2^{f-k'-(f-k)}-1  < 2^{k-k'} = 2^{\Oh\pa{n}}$.
We are only interested in the number of cuts of value at most $f-k'-1$,
but we cannot hope for any better bound:
this is essentially optimal for general graphs.
For example, one could consider a graph where $s$ and $t$ are both connected to
all other $n-2$ vertices and there are no other edges: all $2^{n-2}$ of the
$s$--$t$ cuts have value exactly $n-2$.
However, if the graph has a global minimum cut of value at least $\delta$,
there are at most $n^{\Oh\pa{\frac n\delta}}$ cuts of value at most $n$
(\Cref{lem:large_global_cut}).

To overcome this difficulty, we explore the connection
between the number of $s$--$t$ cuts and sparsity.
We introduce a new technical tool which decomposes the graph into two parts.
The first part $U$ is such that the total degree of vertices in $U$ is small (the sparse part).
The second part $V\setminus U$ induces a subgraph $G\spa{V\setminus U}$,
which has a small number of cuts of value at most $n$.
The algorithm for finding such a decomposition is simple.
It takes a parameter $\delta$ and returns $U$ such that
the total degree of vertices in $U$ is $\Oh\pa{n\delta}$ and
the number of $s$--$t$ cuts of value at most $n$ in $G\spa{V\setminus U}$ is at most
$n^{\Oh\pa{\frac n\delta}}$.
The algorithm starts with $V'= V$ and repeatedly removes from $V'$
a minimal nonempty subset $X$ for which $\abs{E_G\pa{X, V'\setminus X}} \leq 2\delta$
(possibly $X = V'$), until $V' = \emptyset$.
By a standard cut argument and the minimality of $X$, the minimum cut of $G\spa{X}$
is at least $\delta$.
If $X$ has one vertex, we add it to $U$. Otherwise, $X$ becomes a new part of the decomposition.
Then we take $V' \leftarrow V'\setminus X$ and repeat.
Let $\{V_1, \dots, V_m\}$ be the family of the sets $X$ with $\abs X > 1$.
Since in each iteration the number of edges between $X$ and $V'\setminus X$ is at most $2\delta$,
the total number of edges not contained in any $V_i$ is $\Oh\pa{n\delta}$.
Thus, the total degree of vertices in $U$ is $\Oh\pa{n\delta}$.
Moreover, since each subgraph $G\spa{V_i}$ has a minimum cut of value at least $\delta$,
inside each $V_i$ there is a small number of cuts of value $\leq n$ (\Cref{lem:large_global_cut}).
Based on this, we show that the total number of $s$--$t$ cuts of value at most $n$
in the graph $G\spa{V\setminus U}$ is at most $n^{\Oh\pa{\frac n\delta}}$.

The above approach can be simulated with $\Oh\pa{n\delta\log n}$ cut queries
using the Nagamochi--Ibaraki sparsifier~\cite{DBLP:journals/algorithmica/NagamochiI92}.
The sparsifier works as follows: it initializes $F = \emptyset$,
and then, $\ell$ times, finds a spanning forest of $G\setminus F$ and adds it to $F$.
The important property is that for such $F$,
$\abs{E_F\pa{S, T}} \geq \min\pa{\abs{E_G\pa{S, T}}, \ell}$.
Thus, using this sparsifier, we can learn whether any given cut has value
smaller than $\ell$, knowing only the sparse subgraph $F$.
In the cut-query model we can explicitly find spanning forests
using $\Oh\pa{\log n}$ queries per edge,
so we can also find the whole $F$ using $\Oh\pa{\abs{F}\log n}$ queries.

The sparsifier is used in the algorithm as follows. By maintaining $F$ for $G\spa{V'}$
with $\ell = 2\delta+1$, we can find all the cuts of value at most $2\delta$
without new queries.
Thus, in exponential time but without any queries, we can also find the required set $X$
and remove it from $V'$.
Updating spanning forests when removing $X$ is trickier, but can also be done.
In the cut-query model we can also recover
a subgraph $K \subseteq G$ certifying the required properties.
That is, $K$ contains all edges with at least one endpoint in $U$,
all edges between $V_i$ and $V_j$ for $i\neq j$,
and a set of edges certifying that the minimum cut inside each $V_i$ is $\geq \delta$.

We are ready to define the witnesses for $H \supseteq K$
where $K$ is explicitly known to the algorithm.
The construction is based on finding a suitable subset $\C$ of cuts
such that~\Cref{lem:removing_witnesses} is useful.
Recall that there are at most $n^{\Oh\pa{\frac n\delta}}$ cuts
of value $\leq n$ in the graph $H\spa{V\setminus U}$.
For any such cut $(S, T)$, we consider only cuts
$C =(S\cup U_S, T\cup U_T)$, where the partition $U_S\cupdot U_T = U$ minimizes the value of
the cut $C$
(we can find $U_S$ and $U_T$ because we know all edges with at least one endpoint in $U$).
Call the set of those cuts $\C$.
For any other partition $U_S'\cupdot U_T' = U$, the cut $(S\cup U_S', T\cup U_T')$ has value
at least as large as that of $(S\cup U_S, T\cup U_T)$,
so if $\W_H\pa{\C} = 0$, then $\W_H = 0$.
Moreover, initially
$\W_H\pa{\C}
\leq n^{\Oh\pa{\frac n\delta}}\cdot 2^{\Oh\pa{k}}
= 2^{\Oh\pa{\frac n\delta\log n+k}}$.
Thus, the number of iterations of~\Cref{lem:removing_witnesses}
is much smaller than before and we obtain a more efficient algorithm.

\section{Preliminaries}
\label{sec:preliminaries}

\subsection{Notation}
Throughout this paper, we write $G = (V, E_G)$ to denote the input graph on $\abs V = n$ nodes
with two distinguished vertices $s,t\in V$.
We write $\nu\pa{\G}$ to denote the value of a maximum $s$--$t$ flow in $\G$
(equal to the value of a minimum $s$--$t$ cut)
 The graph is undirected and unweighted (and simple).
We will write $H, K, F$ to denote subgraphs of $G$, and denote their sets of edges by
$E_{H}, E_{K}, E_{F}$.
In some of the definitions, we will write $\G$ to denote an arbitrary graph,
and use $\G\spa{S}$ to denote the subgraph induced in $\G$ by a subset of vertices $S$.
Further, $E_\G(S, T)$ will be the set of edges between $S$ and $T$ in $\G$
(thus $\abs{E_\G(S, T)}$ is the value of the cut $(S, T)$).

\subsection{Cut-query model}

With one cut query $(S, T)$ we can learn the value of the cut $\abs{E_G\pa{S, T}}$.

\begin{lemma}[{\cite[Lemma 2.11]{DBLP:conf/soda/JiangNS26}}]
    \label{lem:find_edge}
    Given disjoint subsets $V_1, \dots, V_k \subseteq V$, we can find,
    using $\Oh\pa{\log n}$ queries, an edge with endpoints in two different sets
    $V_i$ and $V_j$, or report that no such edge exists.
\end{lemma}

By applying the above lemma repeatedly we can simulate Kruskal's algorithm:

\begin{corollary}
    \label{cor:spanning_forest}
    Let $F\subseteq G$ be a forest. We can find a spanning forest $\bar{F} \supseteq F$ of $G$
    using $\Oh\pa{\pa{1+\abs{\bar{F}\setminus F}}\log n}$ cut queries.
    In particular, we can find a spanning forest of $G$ in $\Oh\pa{n\log n}$ queries.
\end{corollary}
\begin{proof}
    Apply~\Cref{lem:find_edge} to the connected components of $F$.
    If there is no such edge, we stop.
    Otherwise, we add this edge and repeat.
\end{proof}

The cut-query model can also simulate graph searching algorithms,
in particular, finding augmenting paths:
\begin{lemma}[e.g.,\ {\cite[Corollary 4.3]{DBLP:conf/soda/Anand0001SW25}}]
    \label{lem:augmenting_paths}
    Given an explicitly known subgraph $H \subseteq G$,
    using $\Oh\pa{n\log n}$ queries we can find a subgraph $H \subseteq H' \subseteq G$
    such that $\nu\pa {H'} \geq \nu\pa H + 1$ or determine that $\nu\pa H = \nu\pa G$.
\end{lemma}
\begin{proof}[Proof sketch]
    Let $F \subseteq H$ be the set of edges used by a maximum $s$--$t$ flow in $H$.
    Using $\Oh\pa{n\log n}$ queries we can compute a BFS tree rooted at $s$
    in the residual graph
    ($G$ where each edge from $F$ is directed in the opposite direction to the flow).
    The tree path from $s$ to $t$ is an augmenting path, and we can add it to $H$ to get $H'$.
\end{proof}

\subsection{Cuts in graphs}

We need the following result concerning the total amount of flow on edges.
It is used in~\Cref{sec:weighted} to generalize our result to weighted graphs:

\begin{lemma}[{\cite[Lemma 5.4]{DBLP:conf/innovations/RubinsteinSW18}}]
    \label{lem:total_flow_weight}
In a directed graph $G = (V, E)$ with weights from $\{0, 1, \dots, W\}$,
for every acyclic $s$--$t$ flow (for any $s, t \in V$) of value $f$,
the total flow over all edges is at most $\Oh\pa{n\sqrt{f W}}$.
\end{lemma}

We crucially rely on the following bound:

\begin{lemma}[Bound on the number of small cuts,
    \cite{DBLP:journals/jacm/KargerS96,DBLP:conf/innovations/RubinsteinSW18}]
    Let $\ell\geq 1$ be an integer. If a graph on $n$ vertices has a minimum cut
of value $c\geq 1$, then there are at most $(2n)^{2\ell}$ cuts of value at most $\ell c$.
\label{lem:large_global_cut}
\end{lemma}

We also use the algorithm from~\cite{DBLP:journals/algorithmica/NagamochiI92}:

\begin{lemma}[Sparse subgraph preserving $\alpha$-connectivity,
    \cite{DBLP:journals/algorithmica/NagamochiI92}]
\label{lem:alpha_connectivity}
Given a graph $G$ and a parameter $\alpha$, there exists a subgraph $H$ consisting of at most
$n\alpha$ edges such that for all cuts $(S, T)$:
\[
\min\pa{\abs{E_H\pa{S, T}}, \alpha} = \min\pa{\abs{E_G\pa{S, T}}, \alpha}.
\]
\end{lemma}

The proof is constructive. To find the subgraph $H \subseteq G$, we repeatedly take
a spanning forest $F$ of $G \setminus H$ and add it to $H$.
The union of $\alpha$ such forests preserves small cuts.
To see this, fix a cut $(S, T)$. As long as there is an edge between $S$ and $T$ outside $H$,
at least one such edge is used in the spanning forest.
Thus, after $\alpha$ iterations we have $\abs{E_H(S, T)} \geq \min\pa{\alpha, \abs{E_G(S, T)}}$.
Observe that this algorithm can be easily implemented in the cut-query model:
we can simply use~\Cref{cor:spanning_forest} $\alpha$ times.
This gives an algorithm using $\Oh\pa{n\alpha\log n}$ cut queries to explicitly find
a subgraph of an unknown graph preserving cuts of value at most $\alpha$.

\section{Reducing the number of important cuts}

Following the overview from~\Cref{sec:overview}, we show how to decompose the graph into
a sparse part and a part having a small number of small cuts.
The construction is introduced in~\Cref{sec:decomposition_proof} and then implemented
in the cut-query model in~\Cref{sec:decomposition_implementation}.
In~\Cref{sec:bounding} we show the remaining properties of the decomposition and use it
to bound the total weight of witnesses.

\subsection{Decomposition}
\label{sec:decomposition_proof}

In this subsection we prove the following lemma:

\begin{lemma}
    \label{lem:decomposition}
    For a parameter $\delta$, there exist a subgraph $K \subseteq G$ and a partition of the set
    of vertices $V = V_1 \cupdot \dots \cupdot V_m \cupdot U$, where $m = \Oh\pa{\frac n\delta}$,
    such that:
    \begin{itemize}
        \item the number of edges of $K$ is $\Oh\pa{n\delta}$,
        \item for each edge $e\in G\setminus K$ there is an index $1\leq i \leq m$
        such that $e \in G\spa{V_i}$,
        \item for any $1 \leq i \leq m$, the minimum cut of the induced subgraph $K\spa{V_i}$
        is at least $\delta$.
    \end{itemize}
\end{lemma}

The proof uses~\Cref{alg:decomposition}.
The algorithm keeps track of the set $V'$, initially containing all vertices,
and repeatedly removes from $V'$ a minimal nonempty subset $X$ such that
the value of the cut between $X$ and $V'\setminus X$ is at most $2\delta$.
If the set is a singleton, it is added to $U$.
Otherwise, $X$ is added to $\{V_1, \ldots, V_m\}$, and we prove that
the minimum cut in $G[X]$ is at least $\delta$.
The value $2\delta$ is chosen to guarantee that any cut inside $X$ has value at least $\delta$.

To find minimal nonempty sets $X$ with $\abs{E_{G}\pa{X, V'\setminus X}}\leq 2\delta$,
we use~\Cref{lem:alpha_connectivity}.
That is, we keep track of a subgraph $F \subseteq G\spa{V'}$ that preserves all cuts
of value smaller than $2\delta+1$.
By~\cite{DBLP:journals/algorithmica/NagamochiI92}, such a subgraph $F$
can be obtained as a union
of forests $F = \bigcup_{1\leq i \leq 2\delta+1}F_i$, which can be found
in the cut-query model by repeatedly applying~\Cref{cor:spanning_forest}.
As $V'$ shrinks, we update the forests $F_i$, restricting them to $V'$
and then adding new edges.
Since all cuts of value $< 2\delta+1$ are preserved, we know exactly
which cuts have value $\leq 2\delta$ and we can find an appropriate set $X \subseteq V'$.

\begin{algorithm}
\caption{Finding the decomposition from~\Cref{lem:decomposition}}
\label{alg:decomposition}
\begin{algorithmic}[1]
	\Function{Decomposition}{$\delta$}
        \State $U \leftarrow \emptyset$
        \State $V' \leftarrow V$
        \State $m \leftarrow 0$
        \State $F \leftarrow$ Nagamochi--Ibaraki sparsifier on $V$
            (\Cref{lem:alpha_connectivity}) for $\alpha = 2\delta+1$
        \While{$V' \neq \emptyset$}
            \State $X \leftarrow $ minimal nonempty set
                with $\abs{E_F(X, V'\setminus X)} \leq 2\delta$
            \LineComment{$X$ is found in exponential time. Possibly $X = V'$}
            \If{$\abs{X} > 1$}
                \State $m \leftarrow m+1$
                \State $V_m \leftarrow X$
            \Else
                \State $U \leftarrow U\cup X$
            \EndIf
            \State $V' \leftarrow V' \setminus X$
            \State $F \leftarrow$ Nagamochi--Ibaraki sparsifier on $V'$
                (\Cref{lem:alpha_connectivity}) for $\alpha = 2\delta+1$
        \EndWhile
		\State \Return $\pa{V_1, \dots, V_m, U}$
	\EndFunction
\end{algorithmic}
\end{algorithm}

First, we prove the claim about the sizes of cuts inside $V_i$.
The proof is the standard argument based on the minimality of $X$:

\begin{lemma}
    \label{lem:X_has_large_global_cut}
    The set $X$ found in any iteration of~\Cref{alg:decomposition} either has cardinality $1$,
    or has cardinality at least $\delta+1$ and the minimum cut of $G\spa{X}$ is at least $\delta$.
\end{lemma}
\begin{proof}
    By~\Cref{lem:alpha_connectivity} (the properties of the sparsifier),
    the algorithm correctly chooses $X$ to be a minimal nonempty set
    such that $\abs{E_G(X, V'\setminus{X})} \leq 2\delta$.

    To prove that the minimum cut inside $X$ is at least $\delta$,
    consider any partition $X = X_1 \cupdot X_2$ into two nonempty sets.
    By the minimality of $X$, $\abs{E_G(X_1, V'\setminus{X_1})} > 2\delta$
    and $\abs{E_G(X_2, V'\setminus{X_2})} > 2\delta$.
    Then
    \begin{align*}
    4\delta
    &< \abs{E_G(X_1, V'\setminus{X_1})} + \abs{E_G(X_2, V'\setminus{X_2})} \\
    &= \abs{E_G(X_1, V'\setminus{X})}+\abs{E_G(X_2, V'\setminus{X})}+2\abs{E_G(X_1, X_2)} \\
    &= \abs{E_G(X, V'\setminus{X})}+2\abs{E_G(X_1, X_2)} \leq 2\delta+2\abs{E_G(X_1, X_2)}
    \end{align*}
    since $\abs{E_G(X, V'\setminus{X})} \leq 2\delta$ by the definition of $X$.
    This gives $\abs{E_G(X_1, X_2)} > \delta$.
    
    A minimum cut of value at least $\delta$ implies that either $X$ has size $1$
    or at least $\delta+1$ (because if $\abs{X} > 1$ and $x\in X$,
    then $(\{x\}, X\setminus\{x\})$ is a cut of value at most $\abs{X} - 1$).
\end{proof}

\begin{lemma}
    The decomposition constructed by~\Cref{alg:decomposition} satisfies the following conditions:
    \begin{itemize}
        \item the number of edges in $G\setminus \bigcup_{1 \leq i \leq m}{G\spa{V_i}}$
        is $\Oh\pa{n\delta}$ and the algorithm finds all of them,
        \item for any $1 \leq i \leq m$, the value of the minimum cut in
        the induced subgraph $G\spa{V_i}$ is at least $\delta$,
        \item $m \leq \frac n\delta$.
    \end{itemize}
    \label{lem:decomposition_properties}
\end{lemma}
\begin{proof}
    Observe that for any edge $e$ with endpoints in two different parts of the decomposition
    or with both endpoints inside $U$, there is an iteration
    such that $e$ is between $V'\setminus X$ and $X$.
    Indeed, vertices removed from $V'$ in the same set $X$ are
    in the same part $V_i$ of the decomposition.
    Thus, we can bound the total number of such edges by $2n\delta$:
    the total number of iterations is at most $n$ and in any iteration
    the number of edges between $X$ and $V'\setminus X$ is at most $2\delta$.

    All of the edges between $X$ and $V' \setminus X$ belong to $F$,
    so the algorithm finds them.

    The other conditions follow from~\Cref{lem:X_has_large_global_cut}:
    for any $1 \leq i \leq m$, $V_i$ is the set $X$ found in some iteration
    (so $G\spa{V_i}$ has a minimum cut of value at least $\delta$)
    and the size of each $V_i$ is at least $\delta+1$.
    Thus, $m \leq \frac{n}{\min_i\abs{V_i}} < \frac{n}{\delta}$.
\end{proof}

We are ready to prove~\Cref{lem:decomposition}:

\begin{proof}[Proof of~\Cref{lem:decomposition}]
    Run~\Cref{alg:decomposition}.
    Define $K\subseteq G$ to be a subgraph consisting of
    all edges not contained in any $G\spa{V_i}$
    and a $\delta$-Nagamochi--Ibaraki sparsifier for each induced subgraph $G\spa{V_i}$.
    By~\Cref{lem:decomposition_properties,lem:alpha_connectivity},
    $K$ contains $\Oh\pa{n\delta}$ edges, as claimed.
    Again by~\Cref{lem:decomposition_properties}, the minimum cut of $G\spa{V_i}$ is
    at least $\delta$.
    By~\Cref{lem:alpha_connectivity}, all cuts of $G\spa{V_i}$
    of value at least $\delta$ also have value at least $\delta$ in $K$.
    Thus, the minimum cut of $K\spa{V_i}$ is also at least $\delta$.
\end{proof}

\subsection{Constructing the decomposition in the cut-query model}

\label{sec:decomposition_implementation}

We have to show how to efficiently find the subgraph $K$ from~\Cref{lem:decomposition}.
First, we focus on finding the decomposition.
To do this, we implement~\Cref{alg:decomposition} in the cut-query model.
We use~\Cref{alg:decomposition_cut_query} to find and update
a $\pa{2\delta+1}$-Nagamochi--Ibaraki sparsifier.
The sparsifier $F$ is the union of the forests $F_1, \dots, F_{2\delta+1}$
such that, for every $i$, $F_i$ is a spanning forest of
$G\spa{V'}\setminus\bigcup_{1\leq j < i}F_j$.
Constructing forests is easy: it is just a direct application of~\Cref{cor:spanning_forest}.

Maintaining the forests while $V'$ shrinks is a bit trickier.
The first step is to restrict all forests to the set $V'$.
Then, to achieve the required complexity, we reuse all of the remaining edges.
We first try to extend $F_1$ to a spanning forest by moving edges from $F_i$ for $i>1$,
and then we search for the remaining edges of $F_1$ in the whole graph $G\spa{V'}$.
We then repeat this for $F_2, \dots, F_{2\delta+1}$.
This way, every edge, once added to $F$, is removed from $F$ only when the forests
are restricted to the new $V'$.

\begin{algorithm}
\caption{Subprocedures for~\Cref{alg:decomposition} in the cut-query model}
\label{alg:decomposition_cut_query}
\begin{algorithmic}[1]
	\Function{Initialize-Forests}{$\delta$}
        \For{$i = 1, \dots, 2\delta + 1$}
            \State $F_i \leftarrow$ spanning forest of $G \setminus \bigcup_{j < i} F_j$
                    (using~\Cref{cor:spanning_forest})
        \EndFor
        \State $F \leftarrow \bigcup_{1 \leq i \leq 2\delta+1}{F_i}$
	\EndFunction
	\Function{Update-Forests}{$\delta$, $V'$, $X$}
        \LineComment{$F_1, \dots, F_{2\delta+1}$ form a Nagamochi--Ibaraki sparsifier
                            on $V'$ and we update them to $V'\setminus X$}
        \State $V' \leftarrow V' \setminus X$
        \State $F_i \leftarrow F_i\spa{V'}$ for all $1 \leq i \leq 2\delta + 1$
        \For{$i = 1, \dots, 2\delta + 1$}
            \While{there exists $e \in \bigcup_{i < j \leq 2\delta+1}F_j$
                        such that $F_i\cup\{e\}$ is acyclic}
                \State let $e \in F_j$ be any such edge
                \State $F_i \leftarrow F_i \cup \{e\}$, $F_j \leftarrow F_j \setminus \{e\}$
            \EndWhile
            \State Extend $F_i$ to a spanning forest of $G\spa{V'}\setminus\bigcup_{j < i}F_j$
                    (using~\Cref{cor:spanning_forest})
        \EndFor
        \State $F \leftarrow \bigcup_{1 \leq i \leq 2\delta+1}{F_i}$
	\EndFunction
\end{algorithmic}
\end{algorithm}

\begin{lemma}
    Consider the implementation of~\Cref{alg:decomposition} in the cut-query model,
    where $F$ is initialized and updated using the procedures
    from~\Cref{alg:decomposition_cut_query}.
    Then, the algorithm correctly maintains $F$ such that
    it preserves all cuts of value $\leq 2\delta+1$ in the graph $G\spa{V'}$.
\end{lemma}
\begin{proof}
    We have to prove that the invariant `$F_i$ is a spanning forest of
    $G\spa{V'} \setminus\bigcup_{1 \leq j < i}F_j$' is preserved.
    The invariant trivially holds after the call to the procedure~\textsc{Initialize-Forests}.

    To prove that $F$ is a sparsifier after the procedure~\textsc{Update-Forests},
    notice first that all $F_i$ are always forests.
    Indeed, when we move an edge from $F_j$ to $F_i$ ($i < j$),
    we guarantee that both $F_i$ and $F_j$ are acyclic after the transfer.
    Then, the algorithm extends $F_i$ to
    a spanning forest of $G\spa{V'} \setminus\bigcup_{1 \leq j < i}F_j$.
\end{proof}

We can bound the number of queries used:

\begin{lemma}
    The total number of queries used by the cut-query implementation
    of~\Cref{alg:decomposition} is $\Oh\pa{n\delta\log n}$. 
    \label{lem:potential_queries}
\end{lemma}

\begin{proof}
    Consider the potential function $\Phi = \abs{F} - \abs{V'}\pa{2\delta+1}$.
    After initializing $V'$ and before initializing $F$, $\Phi = -n\pa{2\delta+1}$.
    After the termination of the algorithm, $\Phi = 0$
    (because $V'$ is empty and $F$ is a graph on $V'$).
    During the run of the algorithm, the value of $\Phi$ changes:
    \begin{itemize}
        \item when the sparsifier $F$ is initialized and inside the loop
        in~\textsc{Update-Forests}, $\Phi$ increases by $1$ for every edge added to $F$.
        Note that this loop may move an edge from one forest to another,
        but it does not remove any edge from $F$.
        Finding each new edge of $F$ uses $\Oh\pa{\log n}$ queries by~\Cref{cor:spanning_forest}
        (plus $\Oh\pa{\log n}$ queries for every call to the corollary,
        which sum up to $\Oh\pa{n\delta\log n}$ in total).
        \item when $V'$ shrinks and $F$ is restricted to the new $V'$,
        the value of $\abs{V'}$ decreases by $\abs{X}$.
        Since each $F_i$ is a forest, it has at most $\abs{X}-1$ edges inside $X$,
        and all of them are removed.
        We also remove the edges between $X$ and $V'\setminus X$ from the forests.
        There are at most $2\delta$ of them in total.
        Summing up, the change in $\Phi$ is at least
        \[
        -\pa{2\delta+1}\cdot\pa{\abs{X}-1}-2\delta + \abs{X}\cdot\pa{2\delta+1}
        = 1-\pa{2\delta+1}\cdot\abs{X} + \abs{X}\cdot\pa{2\delta+1} = 1,
        \]
        which is nonnegative.
    \end{itemize}
    Therefore, no call to the procedures from~\Cref{alg:decomposition_cut_query}
    decreases the potential.
    For each increase by $1$, the algorithm uses at most $\Oh\pa{\log n}$ queries.
    Thus, the total number of queries can be bounded by $\Oh\pa{\log n}$ times
    the total increase of the potential, which is at most $n\pa{2\delta+1}$.
\end{proof}

These results are sufficient to conclude that~\Cref{alg:decomposition}
can be implemented efficiently in the cut-query model to find the decomposition.
It remains to find the subgraph $K$ from~\Cref{lem:decomposition}.
This follows directly from the proof of~\Cref{lem:decomposition}.
The pseudocode is shown in~\Cref{alg:find_subgraph}.
The subgraph $K$ is constructed by taking the subset of edges found
during the execution of~\Cref{alg:decomposition} (the ones between $X$ and $V'\setminus X$),
and then adding a $\delta$-Nagamochi--Ibaraki sparsifier for each $G\spa{V_i}$.
The number of queries is bounded by $\Oh\pa{n\delta\log n}$.
In the two-party communication model, the bound on the number of bits is the same,
since the only queries are from~\Cref{cor:spanning_forest}.

\begin{algorithm}
\caption{Finding the subgraph $K$ from~\Cref{lem:decomposition}}
\label{alg:find_subgraph}
\begin{algorithmic}[1]
	\Function{Find-Subgraph}{$\delta$}
		\State $\pa{V_1, \dots, V_m, U} \leftarrow$ \Call{Decomposition}{$\delta$}
        \State $K \leftarrow$ all edges of $G$ found by \Call{Decomposition}{}
        \For{$k = 1, \dots, m$}
            \For{$i = 1, \dots, \delta$}
                \State $F_i \leftarrow$ spanning forest of
                    $G\spa{V_k} \setminus \bigcup_{j < i} F_j$ (using~\Cref{cor:spanning_forest})
                \State $K \leftarrow K \cup F_i$
            \EndFor
        \EndFor
        \State\Return $K$
	\EndFunction
\end{algorithmic}
\end{algorithm}

This way, we have proved the following result:

\begin{lemma}
    \label{lem:decomposition_using_queries}
    The subgraph $K$ from~\Cref{lem:decomposition} can be found explicitly using
    $\Oh\pa{n\delta\log n}$ cut queries in the cut-query model
    or $\Oh\pa{n\delta\log n}$ bits of communication in the two-party communication model.
\end{lemma}

\subsection{Bounding the total weight of witnesses}
\label{sec:bounding}

We are now almost ready to define the set $\C$.
We need the following property of the subgraph $K\subseteq G$
constructed in~\Cref{lem:decomposition}:

\begin{lemma}
    There are at most $n^{\Oh\pa{\frac n\delta}}$ cuts in the induced subgraph
    $K\spa{V\setminus U}$ of value at most $f\leq n$.
    More generally, for any subset $I \subseteq \{1, 2, \dots, m\}$,
    there are at most $n^{\Oh\pa{\abs{I} + \frac f\delta}}$ cuts
    of value at most $f$ in the graph $K\spa{\bigcup_{i \in I}{V_i}}$.
    \label{lem:num_of_cuts}
\end{lemma}
\begin{proof}
    Let $k$ be such that $\frac f\delta \in \hopa{2^k, 2^{k+1}}$.
    For a cut $C = (S, T)$ in $K\spa{V\setminus U} = K\spa{V_1\cup\dots\cup V_m}$
    of value $\abs{E_K\pa{S, T}} \leq f$,
    consider a sequence $\phi(C) = (c_1, \dots, c_m)$ such that:
    \begin{itemize}
        \item if $V_i \subseteq S$ or $V_i \subseteq T$, then $c_i = -1$.
        \item otherwise, the value $\abs{E_K(S\cap V_i, T \cap V_i)}$
        of the cut $(S\cap V_i, T \cap V_i)$ is $\geq \delta$.
        Let $c_i$ be such that
        $\abs{E_K(S\cap V_i, T \cap V_i)} \in \hopa{2^{c_i}\delta, 2^{c_i+1}\delta}$.
    \end{itemize}
    For $j \in\{-1, 0, \dots, k\}$, let $m_j$ be the number of occurrences
    of the number $j$ in the sequence $\phi(C)$.
    Observe that for any $j \in \{0, \dots, k\}$,
    the value of $m_j$ is at most $\frac{f}{2^j\delta}$.
    Indeed, each such element corresponds to at least $2^j\delta$ edges of the cut $C$.
    Thus, the total number of possible values of $\phi$ is at most
    \[
    \prod_{j=0}^{k}(m+1)^{\frac{f}{2^j\delta}} \leq (m+1)^{2\frac{f}{\delta}}
    \leq n^{\frac {2f}\delta}
    \]
    because for each $j\geq 0$ the total number of choices of
    at most $\frac{f}{2^j\delta}$ elements with value $j$ is at most $(m+1)^{\frac{f}{2^j\delta}}$
    (and all elements with value outside $\{0, 1, \dots, k\}$ are equal to $-1$).
    We can also observe that the value $\abs{E_K\pa{S, T}}$ of the cut $C$ is bounded as follows:
    \[
    f\geq\abs{E_K\pa{S, T}}\geq \sum_{1 \leq i\leq m, c_i\neq -1}{2^{c_i}\delta}
    = \sum_{j=0}^{k}{m_j\cdot 2^j\delta}.
    \]
    Thus, $\sum_{j=0}^{k}{m_j\cdot 2^j}\leq \frac f\delta$.

    Now, fix a sequence $(c_1, \dots, c_m)$ in the image of $\phi$
    and count the number of cuts $C=(S, T)$ such that $\phi(C) = (c_1, \dots, c_m)$.
    For this, consider the value $c_i$ and count the number of possible cuts
    $(S\cap V_i, T \cap V_i)$ inside $V_i$:
    \begin{itemize}
        \item if $c_i = -1$, then either $V_i \subseteq S$
        or $V_i \subseteq T$, which gives two possibilities.
        \item if $c_i \geq 0$, then
        $\abs{E_K(S\cap V_i, T \cap V_i)} \in \hopa{2^{c_i}\delta, 2^{c_i+1}\delta}$.
        Since the value of the minimum cut in $K\spa{V_i}$ is at least $\delta$,
        \Cref{lem:large_global_cut} implies that there are at most
        $\pa{2\abs{V_i}}^{2^{c_i+2}} \leq \pa{2n}^{2^{c_i+2}}$ such cuts.
    \end{itemize}
    These estimates suffice to bound the cardinality of
    the preimage of $(c_1, \dots, c_m)$ under $\phi$:
    \begin{align*}
        2^{m_{-1}} \cdot \prod_{1 \leq i\leq m, c_i\neq -1}\pa{2n}^{2^{c_i+2}}
        &\leq 2^{m_{-1}}\cdot \prod_{j=0}^{k}\pa{2n}^{m_j\cdot 2^{j+2}} \\
        &= 2^{m_{-1}}\cdot \pa{2n}^{4\cdot\sum_{j=0}^{k}m_j\cdot 2^{j}}
        \leq 2^{m_{-1}}\cdot \pa{2n}^{\frac{4f}\delta}.
    \end{align*}
    This in turn implies that the total number of cuts of value at most $f$ is
    at most $n^{\frac {2f}\delta}\cdot 2^{\max\pa{m_{-1}}}\cdot \pa{2n}^{\frac{4f}\delta}$.
    For the proof of the first claim: since $m_{-1}\leq m \leq \frac n\delta$,
    this quantity is $n^{\Oh\pa{\frac n\delta}}$.

    For the second claim, we can repeat the argument for the graph
    $K\spa{\bigcup_{i \in I}{V_i}}$.
    However, this time we can use a better bound: $m_{-1}\leq \abs{I}$,
    and $n^{\frac {2f}\delta}\cdot 2^{m_{-1}}\cdot \pa{2n}^{\frac{4f}\delta}
    = n^{\Oh\pa{\abs{I} + \frac f\delta}}$.
\end{proof}

With all these properties of the subgraph $K$, we are ready to explain how to reduce
the total weight of witnesses.
We cannot afford to consider all $s$--$t$ cuts of value $\leq f$: there are too many of them.
Instead, we consider only cuts of value at most $f$ in the subgraph $H\spa{V\setminus U}$.
If $K \subseteq H$, the number of them is much smaller.
Each such cut is then extended to an $s$--$t$ cut of $H$ in a way
that minimizes the value of the cut.
We can do this because all the edges with at least one endpoint in $U$ are known.

\begin{lemma}
    \label{lem:bounding_witnesses}
    Given an explicitly known graph $H$ and parameters $k'< k \leq f \leq \nu\pa{G}$
    such that $K \subseteq H \subseteq G$, we can construct a set $\C$ of $s$--$t$ cuts such that:
    \begin{itemize}
        \item $\abs{\C} \leq n^{\Oh\pa{\frac n\delta}}$,
        \item for any $H\subseteq H'\subseteq G$, if $\W_{H'}\pa{\C} = 0$,
        then $\nu\pa{H'} \geq f-k'$.
    \end{itemize}
\end{lemma}
\begin{proof}
    Recall that $K$ contains all edges with at least one endpoint in $U$.
    The members of the set $\C$ are constructed as follows:
    \begin{itemize}
        \item consider any cut $(S, T)$ in $H\spa{V\setminus U}$ with value at most $f$.
        If $s \in T$ or $t \in S$, discard the cut.
        \item find a partition $U = U_S \cupdot U_T$ minimizing
            the value of the cut $(S\cup U_S, T\cup U_T)$ in $H$,
            with the restriction that $s \in U \implies s\in U_S$ and $t \in U \implies t\in U_T$.
            Insert $(S \cup U_S, T \cup U_T)$ into $\C$.
    \end{itemize}
    Observe that although we do not know the exact value of the cut $(S, T)$,
    we know how to choose $U_S$ and $U_T$ because for any $K \subseteq H' \subseteq G$:
    \begin{align*}
        \abs{E_{H'}(S\cup U_S, T\cup U_T)}
        &= \abs{E_{H'}(S, T)} + \abs{E_{H'}(U_S, T)} + \abs{E_{H'}(S\cup U_S, U_T)} \\
        &= \abs{E_{H'}(S, T)} + \abs{E_K(U_S, T)} + \abs{E_K(S\cup U_S, U_T)}
    \end{align*}
    and the last two terms are known. Thus, the partition $U_S \cupdot U_T$ is independent of $H'$.
    We can iterate over all choices of $(U_S, U_T)$ without making any new queries.

    Since $K \subseteq H$, the bound on the number of such cuts
    follows directly from~\Cref{lem:num_of_cuts}.

    To prove the second property, let $H\subseteq H'\subseteq G$ be
    such that $\W_{H'}\pa{\C} = 0$ (so $H'$ does not have any witnesses).
    Take any $s$--$t$ cut $(S \cup U_S', T \cup U_T')$ where $S\cupdot T = V\setminus U$
    and $U_S'\cupdot U_T' = U$.
    We prove that its value in $H'$ is at least $f-k'$ (and thus $\nu\pa{H'} \geq f-k'$).
    We may assume that the pair $(S, T)$ was considered during the construction of $\C$
    (otherwise the claim is trivial).
    We can now bound:
    \begin{align*}
        f-k'
        &\leq \abs{E_{H'}\pa{S \cup U_S, T \cup U_T}}
        = \abs{E_{H'}(S, T)} + \abs{E_{H'}(U_S, T)} + \abs{E_{H'}(S\cup U_S, U_T)} \\
        &= \abs{E_{H'}(S, T)} + \abs{E_{K}(U_S, T)} + \abs{E_{K}(S\cup U_S, U_T)} \\
        &\leq  \abs{E_{H'}(S, T)} + \abs{E_{K}(U_S', T)} + \abs{E_{K}(S\cup U_S', U_T')}
        = \abs{E_{H'}\pa{S \cup U_S', T \cup U_T'}}
    \end{align*}
    where the first inequality follows from the condition
    that the cut $\pa{S \cup U_S, T \cup U_T}$ is not a witness in $H'$.
\end{proof}

\section{Main result}

In this section we show how to use better bounds on the total weight of witnesses to construct
the flow subgraph efficiently.

\begin{lemma}
    \label{lem:expanding_H}
    Let $\frac k2 = k'< k \leq f \leq \nu\pa G$, and let $H$ be an explicitly known subgraph such that $K\subseteq H\subseteq G$
    and $\nu\pa{H} \geq f-k$.
    Then, there is a deterministic algorithm that uses
    $\Oh\pa{\pa{n\sqrt k + \frac {n^2\log n}{\delta\sqrt{k}}}\log n}$ cut queries and
    outputs $H_{\textnormal{after}}$ such that $H \subseteq H_{\textnormal{after}} \subseteq G$
    and $\nu(H_{\textnormal{after}}) \geq f - k' = f - \frac k2$.
    If the condition $f \leq \nu\pa G$ is not satisfied,
    the algorithm either detects this or outputs a valid $H_{\textnormal{after}}$.
\end{lemma}
\begin{proof}
    Using~\Cref{lem:bounding_witnesses} we first compute the set $\C$.
    Observe that
    \[
    \W_{H}\pa{\C}
    \leq \abs{\C} \cdot 2^{(f-k')-(f-k)}
    \leq n^{\Oh\pa{\frac n\delta}}\cdot 2^{\Oh\pa{k}}
    = 2^{\Oh\pa{\frac n\delta\log n+k}}.
    \]
    We repeatedly apply~\Cref{lem:removing_witnesses} to find a sequence of graphs
    $H=H_0 \subseteq H_1 \subseteq \dots \subseteq H_\ell$
    such that $H_{i+1}=H_i\cup \{e_{i}\}$,
    \[
        \W_{H_{i+1}}\pa{\C}
        \leq \pa*{1-\Omega\pa*{\frac{\sqrt k}{n}}}\cdot \W_{H_i}\pa{\C},
    \]
    and $\ell$ is the first index for which $\W_{H_\ell}\pa{\C} = 0$ holds.
    By~\Cref{lem:bounding_witnesses}, $\nu\pa{H_\ell} \geq f-k'$,
    so we can take $H_{\textnormal{after}} = H_{\ell}$.
    Since $-\log\pa{1-\Omega\pa*{\frac{\sqrt k}{n}}} = \Omega\pa*{\frac{\sqrt k}{n}}$,
    we can estimate
    \[
        \ell \leq \frac{\log{\W_{H}\pa{\C}}}{\Omega\pa*{\frac{\sqrt k}{n}}}
        \leq \Oh\pa*{\pa{k+\frac {n\log n}\delta}\cdot\frac{n}{\sqrt k}}
        = \Oh\pa{n\sqrt k + \frac {n^2\log n}{\delta\sqrt{k}}}.
    \]
    Finding each $H_i$ uses $\Oh\pa{\log n}$ queries,
    so we can bound the number of queries by $\Oh\pa{\ell\log n}$.
    
    The last statement of the lemma follows because the algorithm returns failure
    (which implies $f > \nu\pa G$) if:
    \begin{itemize}
        \item \Cref{lem:removing_witnesses} returns no edge,
        \item the algorithm exceeds the required number of queries,
        \item or the algorithm terminates without producing
        $H_{\textnormal{after}}$ with $\nu\pa{H_{\textnormal{after}}} \geq f-k'$.\qedhere
    \end{itemize}
\end{proof}

To transform~\Cref{lem:expanding_H} into an algorithm, we have to find the right value of $f$.
As discussed in the technical overview in~\Cref{sec:overview},
we can do this using binary search.
However, to save a $\log n$ factor, we perform binary search differently.
Namely, we decrease $k$ by factors of $2$:
for $k = n, \frac n2, \frac n4, \dots, \Oh\pa{\log^2 n}$ we roughly compute the value of
the quotient $\floor{\frac{\nu\pa G}k}$.
The pseudocode for the main procedure is given in~\Cref{alg:find_flow_subgraph}.

\begin{algorithm}
\caption{Finding the flow subgraph of $G$}
\label{alg:find_flow_subgraph}
\begin{algorithmic}[1]
	\Function{Find-Flow-Subgraph}{$\delta$}
		\State $K \leftarrow$ \Call{Find-Subgraph}{$\delta$} \Comment{\Cref{alg:find_subgraph}}
        \State $H \leftarrow K$
        \For{$k = n, \frac n2, \dots, \frac n{2^i}, \dots, \Oh\pa{\log^2 n}$}
            \LineComment{invariant: $\nu\pa{G}\in\hopa{\nu\pa{H}, \nu\pa{H}+2k}$}
            \While{the algorithm of~\Cref{lem:expanding_H} for $f = \nu\pa{H}+k$ finishes\\
                    \qquad\qquad within the required number of queries and does not fail}
                \State $H \leftarrow$ result of the algorithm from~\Cref{lem:expanding_H}
            \EndWhile
            \LineComment{after the while loop $\nu\pa{G} < \nu\pa{H}+k$}
        \EndFor
        \LineComment{now $\nu\pa{G} = \nu\pa{H}+\Oh\pa{\log^2 n}$}
        \While{$\nu\pa H < \nu\pa G$ (there exists an augmenting path)}
                        \Comment{\Cref{lem:augmenting_paths}}
            \State add such a path to $H$
        \EndWhile
        \State\Return $H$
	\EndFunction
\end{algorithmic}\end{algorithm}

\begin{lemma}\label{lem:flow_bin_search}
    We can learn the flow subgraph of $G$ using
    \[
    \Oh\pa{n\delta \log n + n\sqrt n\log n + \frac {n^2}{\delta}\log n}
    \]
    cut queries.
\end{lemma}

\begin{proof}
    Consider~\Cref{alg:find_flow_subgraph}.
    First, using~\Cref{lem:decomposition_using_queries}, the algorithm finds the subgraph $K$
    satisfying~\Cref{lem:decomposition}.
    Then, it loops over $k$ from $n$ to $\Oh\pa{\log^2 n}$, halving it in each iteration,
    while maintaining the invariant that $\nu\pa{G}\in\hopa{\nu\pa H, \nu\pa H+2k}$.
    To update the invariant after halving $k$,
    the algorithm uses~\Cref{lem:expanding_H} a constant number of times:
    while the invariant does not hold, it expands $H$ so that $\nu\pa H$ increases
    by at least $\frac k2$.
    After the loop, $\nu\pa H + \Oh\pa{\log^2 n} = \nu\pa G$ and we switch to finding augmenting paths.
    
    Finding $K$ uses $\Oh\pa{n\delta \log n}$ queries.
    Since for each $k$ there is a constant number of calls to~\Cref{lem:expanding_H},
    the total number of queries used by these calls is
    $\Oh\pa{n\sqrt n\log n + \frac {n^2}{\delta}\log n}$.
    Notice that there is no additional $\log n$ factor, despite the $\Oh\pa{\log n}$ calls:
    over the different calls of~\Cref{lem:expanding_H}, each of the two terms forms
    a geometric sequence.
    By~\Cref{lem:augmenting_paths}, finding augmenting paths uses $\Oh\pa{n\log^3 n}$ queries.
\end{proof}

Taking $\delta=\sqrt n$, we deduce the following theorem:

\main*

The theorem holds for the number of bits in the two-party communication model
because~\Cref{cor:spanning_forest} and~\Cref{lem:removing_witnesses,lem:augmenting_paths}
are the only subprocedures that use queries, and all of them also hold
in the two-party communication model.

\section{Smaller values of the flow}

When the value of the flow $\nu\pa G$ is much smaller than $n$,
the number of edges in the flow subgraph is bounded by $\Oh\pa{n\sqrt{\nu\pa G}}$
(\Cref{lem:total_flow_weight}). 
Thus, applying the previous procedure uses substantially more queries than necessary.
We show how to improve the dependence on $\nu\pa G$.
For the generalization, we first show how to further reduce the total weight of witnesses we consider
so that it depends on the flow lower bound $f$, not on $n$.
The algorithm then uses a similar main loop.

In our argument reducing the total weight of witnesses (\Cref{lem:bounding_witnesses}),
we use~\Cref{lem:num_of_cuts} to bound the number of cuts.
However, the bound on the number of cuts of value $\leq f\leq n$ does not depend on $f$.
The reason for this is simple: only the edges inside the sets $V_i$ contribute to the bound.
If $V_i$ lies entirely on one side of the cut, it contributes no cut edges,
so the bound has to consider all $2^m$ combinations of assigning $V_1, \dots, V_m$
to the two sides of the cut.
We address this issue by fixing a set $I\subseteq\{1, \dots, m\}$ with $\abs{I} \leq \frac f\delta$,
containing the indices of the sets $V_i$ that the cut is allowed to split.
The other sets $V_i$ are not split by the cut and are treated in the same way
as the elements of $U$:
for each $i\not\in I$, we contract $V_i$ to one vertex and determine, without new queries,
on which side of the cut it should optimally belong.
Using this idea, we obtain the following improvement:

\begin{lemma}
    \label{lem:bounding_witnesses_better}
    In~\Cref{lem:bounding_witnesses}, we can improve the bound on the size of $\C$
    to $\abs{\C} \leq n^{\Oh\pa{\frac f\delta}}$ by a different construction.
\end{lemma}
\begin{proof}
    We change the definition of $\C$. The members are now generated as follows:
    \begin{itemize}
        \item take any subset $I \subseteq \{1, \dots, m\}$ of size $\abs{I} \leq \frac f\delta$.
        \item consider any cut $(S, T)$ in $H\spa{\bigcup_{i\in I}V_i}$ with value at most $f$.
        If $s \in T$ or $t \in S$, discard the cut.
        \item let $W = U\cup\bigcup_{i\not\in I}{V_i}$.
        Find a partition $W = W_S \cupdot W_T$ minimizing the value
        of the cut $(S\cup W_S, T\cup W_T)$ in $H$,
            with the restrictions that:
            \begin{itemize}
                \item $s \in W \implies s\in W_S$,
                \item $t \in W \implies t\in W_T$,
                \item for any $i \not\in I$, $V_i \subseteq W_S$ or $V_i\subseteq W_T$.
            \end{itemize}
       and add $(S \cup W_S, T \cup W_T)$ to $\C$.
    \end{itemize}
    Observe that although we do not know the exact value of the cut $(S, T)$,
    we are only interested in partitions $(W_S, W_T)$ that do not split any $V_i$
    with $i\not\in I$.
    We also know explicitly all the edges with at least one endpoint in $U$
    and all edges between different sets $V_i$.
    Thus, we can iterate over all choices of $(W_S, W_T)$ without making any queries.

    There are at most $(m+1)^{\frac{f}{\delta}} \leq n^{\frac{f}{\delta}}$ choices of $I$.
    Since $K \subseteq H$, the bound on the number of cuts $(S, T)$ for this value of $I$
    follows from the second assertion in~\Cref{lem:num_of_cuts}:
    there are at most $n^{\Oh\pa{\abs{I} + \frac f\delta}}=n^{\Oh\pa{\frac f\delta}}$ cuts
    of value at most $f$ in the graph $H\spa{\bigcup_{i\in I}{V_i}}$.
    This gives the required bound on $\abs{\C}$. 

    To prove the second property of~\Cref{lem:bounding_witnesses} for the new set $\C$,
    let $H\subseteq H'\subseteq G$ be such that $\W_{H'}\pa{\C} = 0$.
    Take any $s$--$t$ cut $(S', T')$.
    Let $I$ be the set of indices $i$
    such that neither $V_i\subseteq S'$ nor $V_i\subseteq T'$ holds,
    and let $W = U\cup\bigcup_{i\not\in I}{V_i}$.
    Finally, let $S = S'\setminus W$, $T = T'\setminus W$,
    $W_S' = S'\cap W$,
    $W_T' = T'\cap W$. 
    We prove that the value of the cut $(S \cup W_S', T \cup W_T')$ is at least $f-k'$.

    We can assume that the value of the cut $\abs{E_{H'}\pa{S, T}}$ is at most $f$
    (since otherwise the claim is trivial).
    Since, for each $i \in I$, the cut splits $V_i$,
    the value of the cut $\abs{E_{H'}\pa{S\cap V_i, T\cap V_i}}$ is
    at least $\abs{E_{K}\pa{S\cap V_i, T\cap V_i}} \geq \delta$.
    Thus, each index $i\in I$ corresponds to at least $\delta$ cut edges.
    Therefore, $\abs{I} \leq \frac{f}\delta$ and the triple $(I, S, T)$
    was considered in the first two steps of the generation of $\C$.
    Moreover, $W_S' \cupdot W_T'$ is a partition of $W$ that was considered as
    a candidate pair in the third step of the generation of $\C$. 
    Therefore, we can bound as in~\Cref{lem:bounding_witnesses}:
    \begin{align*}
        f-k'
        \leq \abs{E_{H'}\pa{S \cup W_S, T \cup W_T}}
        \leq \abs{E_{H'}\pa{S \cup W_S', T \cup W_T'}}
    \end{align*}
    where the first inequality follows from the condition that
    the cut $\pa{S \cup W_S, T \cup W_T}$ is not a witness of $H'$.
\end{proof}

Based on this, we can immediately improve~\Cref{lem:expanding_H}:

\begin{lemma}
    \label{lem:expanding_H_better}
    Let $\frac k2 = k'< k \leq f \leq \nu\pa G$, and let $H$ be an explicitly known subgraph
    such that $K\subseteq H\subseteq G$
    and $\nu\pa{H} \geq f-k$. Then, there is a deterministic algorithm that uses
    $\Oh\pa{\pa{n\sqrt k + \frac {nf\log n}{\delta\sqrt{k}}}\log n}$ cut queries and
    outputs $H_{\textnormal{after}}$ such that $H \subseteq H_{\textnormal{after}} \subseteq G$
    and $\nu(H_{\textnormal{after}}) \geq f - k' = f - \frac k2$.
    If the condition $f \leq \nu\pa G$ is not satisfied,
    the algorithm either detects this or outputs a valid $H_{\textnormal{after}}$.
\end{lemma}

If we assume that $\nu\pa{G} \leq F$, we can learn the flow subgraph with lower query complexity:

\begin{lemma}\label{lem:flow_bin_search_better}
    Assume $\nu\pa{G} \leq F$.
    We can learn the flow subgraph of $G$ using $\Oh\pa{n\sqrt F\log n + n\log^3 n}$ cut queries.
\end{lemma}
\begin{proof}
    First, we show that
    \[
        \Oh\pa{n\delta \log n + n\sqrt F\log n + \frac {nF}{\delta}\log n + n\log^3 n}
    \]
    queries suffice.
    We run~\Cref{alg:find_flow_subgraph} with
    $k = F, \frac F2, \dots, \frac F{2^i}, \dots, \Oh\pa{\log^2 n}$
    instead of $n, \frac n2, \dots, \Oh\pa{\log^2 n}$.
    The proof is analogous to the proof of~\Cref{lem:flow_bin_search},
    using~\Cref{lem:expanding_H_better} instead of~\Cref{lem:expanding_H}.
    However, this time the last term, $n\log^3 n$ is significant for small values of $F$.

    Taking $\delta = \sqrt{F}$ gives an algorithm
    using $\Oh\pa{n\sqrt F\log n + n\log^3 n}$ cut queries.
\end{proof}

By a standard doubling argument, this immediately implies the theorem:

\mainbetter*
\begin{proof}
    Consider the following algorithm. For $F=1, 2, 4, \dots, 2^i, \dots$,
    run the algorithm from \Cref{lem:flow_bin_search_better}
    for $\Theta\pa{n\sqrt F\log n + n\log^3 n}$ cut queries
    (the constant under $\Theta$ is the same as the one hidden in the $\Oh$ notation of the lemma).
    If the algorithm terminates within that many queries,
    we have found a maximum flow subgraph and can terminate the loop
    (\Cref{alg:find_flow_subgraph} finishes only when there is no augmenting path).

    This uses $\Oh\pa{n\sqrt 1\log n + n\sqrt 2\log n + \dots + n\sqrt F\log n + n\log^4 n}
    = \Oh\pa{n\sqrt F\log n + n\log^4 n} = \Oh\pa{n\sqrt{\nu\pa G}\log n + n\log^4 n}$ cut queries
    since the terms form a geometric series.
    
    Similarly to~\Cref{th:main}, this theorem also holds for
    the number of bits in the two-party communication model.
\end{proof}

We remark that it is possible to decrease the number of logarithms in the last term to $2$
by slightly manipulating with the parameters of~\Cref{alg:find_flow_subgraph} for small values of $F$.

\section{Graphs with bounded weights}

\label{sec:weighted}

In this section we generalize our result to undirected graphs with positive integer edge weights
(capacities) $w(e)$ bounded by $W \leq n$.
By replacing each weighted edge with the appropriate number of copies of a unit edge,
one can also view these graphs as multigraphs.
However, we emphasize that the notion of a subgraph differs:
in weighted graphs, each edge either belongs to the subgraph or not,
while in multigraphs, each copy of an edge may belong to the subgraph independently of the others.
We use the former definition of a subgraph.

Notice that we can learn the weight of an edge using $\Oh\pa{1}$ queries:
it suffices to query the cut between the endpoints of the edge.
Because of this, and since weighted graphs can be viewed as multigraphs,
all the basic results from~\Cref{sec:preliminaries} also hold for weighted graphs.

To prove analogues of the main theorems,
we need a weighted analogue of~\Cref{lem:removing_witnesses}.
Another purpose of this section is to actually prove~\Cref{lem:removing_witnesses},
since it is a modification of what is used in~\cite{DBLP:conf/soda/JiangNS26}.

Recall the setting of~\Cref{lem:expanding_H}.
We are explicitly given a subgraph $H\subseteq G$ and parameters $k'<k\leq f\leq \nu\pa G$,
where $k'=\frac{k}2$ and $\nu\pa{H} \geq f-k$.
Our goal is to find a subgraph $H\subseteq H_{\textnormal{after}} \subseteq G$
such that $\nu\pa{H_{\textnormal{after}}} \geq f-k'$.
For this we define witnesses such that
for any $H\subseteq H' \subseteq G$ the following properties hold:
\begin{itemize}
    \item $\nu\pa{H'}$ is at least $f-k'$ if and only if the set of witnesses of $H'$ is empty.
    \item we can efficiently find an edge $e$ such that after adding $e$ to $H'$,
    the total weight of witnesses decreases by a fixed factor.
\end{itemize}
Previously, we constructed a set $\C$ of $s$--$t$ cuts such that
$\nu\pa{H'} \geq f-k'$ if and only if all cuts from $\C$ have value at least $f-k'$ in $H'$.
In terms of witnesses, this means that $\W_{H'}\pa{\C} = 0$ implies $\W_{H'}=0$ and
the first of the above properties holds trivially.

For the second property, observe that:

\begin{lemma}
    \label{lem:removing_cut_witnesses}
    Let $e \in G\setminus H$ be an edge crossing the cut $C=(S, T)$.
    Then
    \[
        \W_{H\cup\{e\}}(C) \leq \frac12\W_H(C).
    \]
\end{lemma}
\begin{proof}
    Denote $x = \abs{E_{H}(S, T)}$. Then $\abs{E_{H\cup\{e\}}(S, T)} = x + w(e)$.
    We can express $\W_H(C)$ and $\W_{H\cup\{e\}}(C)$ in terms of $x$ by:
    \begin{align*}
        \W_H(C) = \max\pa{2^{f-k'-x}-1, 0} \quad \text{ and }
        \quad \W_{H\cup\{e\}}(C) = \max\pa{2^{f-k'-x-w(e)}-1, 0}.
    \end{align*}
    Since $\W_{H\cup\{e\}}(C) \leq \W_H(C)$, it suffices to consider the case when
    $\W_{H\cup\{e\}}(C) > 0$ or, equivalently, $x+w(e) < f-k'$.
    Then:
    \[
    \frac12\cdot \W_H(C) = \frac12\cdot \pa{2^{f-k'-x}-1} > 2^{f-k'-x-1}-1
    \geq 2^{f-k'-x-w(e)}-1 = \W_{H\cup\{e\}}(C)
    \]
    since $w(e) \geq 1$.
\end{proof}

This implies that to decrease $\W_H(\C)$ by a fixed factor,
we only need an edge crossing witnesses of large total weight.
To prove the existence of such an edge in weighted graphs (and for $\W_H(\C)$ instead of $\W_H$),
we follow the proof from~\cite{DBLP:conf/soda/JiangNS26}:

\begin{lemma}[Generalization of Claim 5.6 of~\cite{DBLP:conf/soda/JiangNS26}]
    \label{lem:edge_in_many_cuts}
    Assume $k'=\frac{k}2$, $f \leq \nu\pa G$ and $\nu\pa{H} \geq f-k$. Let $\C$ be any set of $s$--$t$ cuts.
    There exists an edge $(u, v) \in G\setminus H$ that crosses the cuts from $\C$ whose total weight is at least an
    $\Omega\pa{\frac{k'}{n\sqrt{kW}}}=\Omega\pa{\frac{\sqrt{k}}{n\sqrt{W}}}$
    fraction of $\W_H(\C)$.
\end{lemma}
\begin{proof}
    We can assume that $\W_H(\C)> 0$.
    Analogously to~\cite{DBLP:conf/soda/JiangNS26}, for $v\in V$ let
    \[
    z_v=\frac{1}{\W_H(\C)}\cdot\sum_{\substack{(S, T) \in \C\\\text{such that }v \in T}}{\W_H(S, T)}
    \]
    be the weighted fraction of witnesses such that $v$ is on the same side of the cut as $t$.
    Since all cuts are $s$--$t$ cuts, $z_s=0$ and $z_t=1$.
    To prove the lemma it suffices to find $(u, v)\in G\setminus H$ such that
    $\abs{z_u-z_v} \geq \Omega\pa{\frac{k'}{n\sqrt{kW}}}$.
    
    Since all witnesses correspond to cuts of value at most $f-k'-1$, we can bound:
    \begin{align*}
        f-k'-1
        &\geq \frac{1}{\W_H(\C)} \cdot 
            \sum_{(S, T) \in \C}\W_H(S, T)\cdot w\pa{H\cap\pa{S\times T}}\\
        &= \sum_{(u, v) \in H} \frac{w(u,v)}{\W_H(\C)}
            \sum_{\substack{(S, T) \in \C\text{ such that}\\ (u, v) \text{ crosses } (S, T)}}\W_H(S, T)\\
        &= \sum_{(u, v) \in H} \frac{w(u,v)}{\W_H(\C)}
            \sum_{\substack{(S, T) \in \C\text{ such that}\\\text{exactly one of } u, v \text{ is in }T}}\W_H(S, T)\\
        &\geq \sum_{(u, v) \in H} \frac{w(u,v)}{\W_H(\C)}
            \cdot \abs*{\sum_{\substack{(S, T) \in \C\text{ such that } u\in T}}\W_H(S, T)
            -\sum_{\substack{(S, T) \in \C\text{ such that } v\in T}}\W_H(S, T)}\\
        &= \sum_{(u, v) \in H}w(u,v) \cdot\abs{z_u-z_v}.
    \end{align*}
    Take $Q \subseteq G\setminus H$ and a weight function $w' : Q \to \{1, 2, \dots, W\}$ such that:
    \begin{itemize}
        \item the total weight $w'$ of edges of $Q$ is $\Oh\pa{n\sqrt{kW}}$,
        \item and $\nu\pa{H\cup Q} \geq f$, where edges in $Q$ have weights $w'$.
    \end{itemize}
    The existence of $Q$ follows from~\Cref{lem:total_flow_weight} applied
    to the flow of value $k$ in the residual graph of $G$ with respect to a flow of value $f-k$ in $H$
    (in the residual graph, each edge has capacity at most $2W$).
    For $e \in Q$, $w'(e)$ is the amount of flow through $e$ in the residual graph.
    We get
    \begin{align*}
        \sum_{(u, v) \in H}w(u, v)\cdot \abs{z_u-z_v}
            + \sum_{(u, v) \in Q}w'(u, v)\cdot \abs{z_u-z_v}
        \geq \sum_{i \in \spa{f}}
            \sum_{\substack{(u, v) \text{ in the}\\i\text{-th flow}}}\abs{z_u-z_v}
        \geq \sum_{i \in \spa{f}}\abs{z_s-z_t} = f.
    \end{align*}
    Thus, combining the two inequalities above we get
    \[\sum_{(u, v) \in Q}w'(u,v) \cdot\abs{z_u-z_v} \geq f-(f-k'-1) = k'+1.\]
    Since $Q$ is such that the total flow through edges satisfies
    $\sum_{(u, v) \in Q}w'(u,v) =\Oh\pa{n\sqrt{kW}}$,
    there exists an edge $(u,v) \in Q \subseteq G \setminus H$ such that
    $\abs{z_u-z_v} \geq \Omega\pa{\frac{k'}{n\sqrt{kW}}}$, which was to be proven.
\end{proof}

We are finally ready to prove:

\begin{lemma}[Weighted version of~\Cref{lem:removing_witnesses}]
    \label{lem:removing_witnesses_weighted}
    Let $G$ be a weighted graph with weights bounded by $W\leq n$.
    Assume $k'=\frac{k}2$, $f \leq \nu\pa G$ and $\nu\pa{H} \geq f-k$.
    Let $\C$ be any set of $s$--$t$ cuts.
    Then there exists an edge $e \in G \setminus H$ such that
    \[
        \W_{H \cup \{e\}}\pa{\C}
        \leq \pa{1-\Omega\pa{\frac{\sqrt k}{n\sqrt W}}}\cdot \W_H(\C).
    \]
    Moreover, $e$ can be found deterministically using $\Oh\pa{\log n}$ queries
    in the cut-query model or using $\Oh\pa{\log n}$ bits of communication
    in the two-party communication model.
\end{lemma}
\begin{proof}
    The proof follows Section 5 of~\cite{DBLP:conf/soda/JiangNS26}.
    Our~\Cref{lem:removing_cut_witnesses} is 
    an analogue of~\cite[Claim 5.4]{DBLP:conf/soda/JiangNS26}.
    By~\Cref{lem:edge_in_many_cuts}, which generalizes~\cite[Claim 5.6]{DBLP:conf/soda/JiangNS26}
        there is an edge satisfying the condition of the lemma.
    By~\cite[Claim 5.7 and Lemma 5.8]{DBLP:conf/soda/JiangNS26} we can find such an edge.
\end{proof}

We now explain how the previous results generalize to weighted graphs.
The decomposition in~\Cref{sec:decomposition_proof,sec:decomposition_implementation}
can be implemented for weighted graphs
(since one can view them as multigraphs and each forest in the Nagamochi--Ibaraki sparsifier
uses only unit edges of the multigraph).
However, the guarantee is slightly worse:
each part $V_i$ has a minimum cut of value at least $\delta$ and this implies that
$\abs{V_i} \geq \frac{\delta}{W}$.
Thus, the number of parts is $\Oh\pa{\frac{nW}{\delta}}$.
All other guarantees from~\Cref{lem:decomposition} are the same.
This means that we cannot use the first statement in~\Cref{lem:num_of_cuts},
which uses the bound on the number of parts.
However, \Cref{lem:bounding_witnesses_better} uses only
the second statement of~\Cref{lem:num_of_cuts}
and does not rely on the number of parts in the decomposition.
Hence, \Cref{lem:bounding_witnesses_better} holds for weighted graphs.

We construct a small set of cuts $\C$ from~\Cref{lem:bounding_witnesses_better}
($\abs{\C} \leq n^{\Oh\pa{\frac f\delta}}$) such that if $\W_{H'}\pa{\C}=0$,
then $\nu\pa{H'}\geq f-k'$.
With this set $\C$, an analogue of~\Cref{lem:expanding_H_better}
also holds but uses more queries.
\Cref{lem:removing_witnesses_weighted} has an additional $\sqrt{W}$ factor,
so an analogue of~\Cref{lem:expanding_H_better} for weighted graphs uses
$\Oh\pa{\pa{n\sqrt k + \frac {nf\log n}{\delta\sqrt{k}}}\sqrt{W}\log n}$ queries
(because it removes witnesses more slowly).

This additional $\sqrt{W}$ factor also has to be included in~\Cref{lem:flow_bin_search_better}.
By choosing $\delta = \sqrt{FW}$ we get:

\begin{lemma}\label{lem:flow_bin_search_weighted}
    Let $G$ be a weighted graph with weights bounded by $W\leq n$. Assume $\nu\pa{G} \leq F$.
    We can learn the flow subgraph of $G$ using $\Oh\pa{n\sqrt{FW}\log n+n\log^3 n}$
    cut queries.
\end{lemma}

Using the same binary search as in~\Cref{th:main_better}, we get:

\begin{theorem}\label{th:weighted}
    We can learn the flow subgraph of an undirected \emph{weighted} graph $G$
    with weights bounded by $W\leq n$ by a deterministic algorithm
    using $\Oh\pa{n\sqrt{\nu\pa GW}\log n + n\log^4 n}$ cut queries in the cut-query model
    or using $\Oh\pa{n\sqrt{\nu\pa GW}\log n + n\log^4 n}$ bits of communication 
    in the two-party communication model.
\end{theorem}

Anand, Saranurak, and Wang~\cite{DBLP:conf/soda/Anand0001SW25} proved that
a theorem of this type implies that we can compute a global minimum cut
with roughly the same complexity.
That is, they gave a reduction that calls a maximum $s$--$t$ flow algorithm in three places:
\begin{itemize}
    \item the algorithm in~\cite[Theorem 5.6]{DBLP:conf/soda/Anand0001SW25}
    constructs an instance of unweighted $s$--$t$ flow of size $\Oh\pa{n}$.
    \item \cite[Lemma 5.11]{DBLP:conf/soda/Anand0001SW25} uses
    graphs with all edges having unit weights except for the edges incident to the sink $t$.
    The total size of these graphs is $\Oh\pa{n}$.
    We now argue that we can reduce to unweighted graphs.
    
    Given such a graph $H$ with $n'$ vertices, we create an instance $H'$ with unit weights
    such that the maximum flow in $H$ can be recovered from the maximum flow in $H'$.
    We may assume that there is no edge between $s$ and $t$
    (every maximum flow saturates it, so the reduction to this case is trivial)
    and thus that the flow value is at most $n'$.
    We initialize $H'$ with the edges of $H$, except those incident to $t$.
    Then we add two layers to $H'$, each consisting of $n'$ fresh vertices. 
    We add all edges between the two layers and between the second layer and $t$.
    Then, for each vertex $u\neq s$ with an edge $(u, t)$ of weight $w$,
    we add to $H'$ edges from $u$ to exactly $\min\pa{w, n'}$ vertices of the first layer.
    
    We claim that the following correspondence between maximum flows in $H$ and $H'$ holds:
    \begin{itemize}
        \item given a flow in $H'$, for each vertex $u$ we determine how many
            (signed) units of flow go from $u$ to the first layer
            and let this many units of flow pass through $(u, t)$ in $H$.
        \item given a flow in $H$, we can determine how many units of flow go through $(u, t)$
            and let this many units of flow pass from $u$ to the first layer in $H'$.
            Then, there is a maximum flow between the two layers
            (because the flow value is at most $n'$ and it is a complete bipartite graph).
    \end{itemize}
    \item expander decomposition \cite[Theorem A.4]{DBLP:conf/soda/Anand0001SW25}
    calls a maximum $s$--$t$ flow algorithm for graphs with
    edge weights bounded by $\polylog\pa{n}$.
\end{itemize}
In all the above instances, the maximum flow value is at most $\nu \leq \pa{n'-1}W$,
where $n'$ is the size of the instance.
Thus, if we use our $\tilde\Oh\pa{n\sqrt{\nu\pa GW}} \leq \tilde\Oh\pa{n\sqrt{n}W}$
algorithm instead of the $\tilde\Oh\pa{n^{5/3}W}$ algorithm
from~\cite{DBLP:conf/soda/Anand0001SW25}, we get:

\globalcut*

\bibliographystyle{alpha}
\bibliography{biblio}

\end{document}